\documentclass[10pt]{article}

\usepackage[packora]{adit_boxed_paper}
\paperpreset{Delta}

\usepackage[section]{placeins}

\usepackage[square,numbers,sort&compress]{natbib}
\usepackage{bm}
\usepackage{float}
\usepackage[section]{placeins}
\usepackage{subcaption}
\usepackage{multirow}
\usepackage{nicefrac}
\usepackage{siunitx}
\graphicspath{{figures/}}

\papertitle{FrankenAMT: A deformed transformer-classifier for symbolic beat tracking}

\paperauthors{%
\mbox{Marin Jezidžić$^{1}$}, \mbox{Matej Mihelčić$^{2,3}$}
}

\paperaffiliations{%
$^1$Atomic Intelligence, Zagreb, Croatia, $^2$University of Zagreb, Faculty of Science, Department of Mathematics, Zagreb, Croatia, $^3$Ruđer Bošković Institute, Division of Computing and Data Science, Zagreb, Croatia
}

\paperabstract{%
Beat and downbeat trackers for symbolic music are usually trained with beat labels, mostly on piano performances.
We test whether a music generator trained without beat labels, the Anticipatory Music Transformer (AMT), can serve as the basis of such a tracker.
We take its state after the eighth block at every note and distill that part of the generator (158\,M parameters) into a model of 24.4\,M parameters, trained without beat labels to reproduce the state.
We train a classifier on top of the hidden states of the distilled model using beat labels on the same dataset that was used to train PM2S and M2BERT. Output of every model used for beat-tracking in this work is decoded with post-processing of PM2S.
We evaluate the proposed framework on 24 datasets: 8 with piano and 16 with guitar, melody lines, strings, choir, ensembles, drums and transcribed audio.
The FrankenAMT with the SVM classifier reaches a mean beat F-measure of 72.5 and a mean downbeat F-measure of 65.2 over 24 benchmark datasets outperforming competing approaches. The PM2S reaches 65.0 and 45.5, whereas M2BERT, fine-tuned from its released checkpoint, reaches 64.2 and 58.1.
The proposed tracker outperforms PM2S on 5 out of 8 piano datasets for beats and on 7 out of 8 datasets for downbeats. It surpasses M2BERT on 5 out of 8 and 5 out of 8 datasets respectively. The presented tracker also shows superior generalization ability compared to PM2S and M2BERT approaches, outperforming them on all 16 non-piano datasets, although its classifier was trained with piano labels only. The code will be published upon acceptance of the manuscript.

}

\paperfooter{%
\paperinfoitem{Correspondence:}{ Marin: \href{mailto:marin.jezidzic@atmc.ai}{marin.jezidzic@atmc.ai}}
\paperinfoitem{Keywords:}{Beat Tracking, Anticipatory Music Transformer, Knowledge Distillation, Music Generation Models}
}
\paperlogo{\includegraphics[height=20pt]{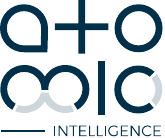}}
\hypersetup{pdftitle={FrankenAMT: A deformed transformer-classifier for symbolic beat tracking}}

\begin{document}
\makepaperheader

\section{Introduction}
\label{sec:intro}

Beat and downbeat tracking places the notes of a performance on a metrical grid, a step needed to convert performance MIDI into a score.
Performance MIDI stores the time of each note in seconds. It does not store where the beats and the bar lines are.
Music notation and rhythm analysis need these positions.
Tasks of beat and downbeat tracking are difficult because performers change the tempo and play notes early or late, so the beats are not evenly spaced.

In this work, we propose a novel framework for beat tracking based on the intermediate state of the music generation model, the Anticipatory Music Transformer~\cite{thickstun2024anticipatory}. To select the appropriate portion of the generator layers, we aligned with two established findings. Skean et al.~\cite{skean2025layer} report that the intermediate layers of language models give better results on downstream tasks than the last layer, and they explain this as a balance that each layer strikes between compressing its input and preserving the signal a task needs. Probing trains a small classifier on the state of some selected layer~\cite{alain2016probes} and allows detecting if a probed layer contains knowledge of some specific property of interest. It has been shown that language models hold linguistic structure they were not trained to output~\cite{tenney2019bert}. It should be noted that the states of an audio music generator have already been used as features for retrieval tasks~\cite{castellon2021codified}. We find the same pattern for beats in a symbolic music generator: in the Anticipatory Music Transformer~\cite{thickstun2024anticipatory}, trained on Lakh MIDI, a classifier on the per-note state after block 8 separates downbeat notes from other notes with an area under the ROC curve (AUC) of 0.95 on performances that it was not trained on (beats: 0.92). At the input layer the AUC is 0.54 (0.52), and at the last layer it is about 0.01 lower than after block 8 for both beats and downbeats.  This is consistent with findings of Skean et al.  After detecting the sweet spot for beat and downbeat detection, we distilled the first eight blocks of the generator into a model of 24.4\,M parameters, which is trained without beat labels to reproduce this state. A light classifier finds the beats and the downbeats utilizing the output of the distilled model and being trained with beat and downbeat labels of piano performances.

The result points to the recipe that wav2vec~2.0 established for speech~\cite{baevski2020wav2vec}: learn the representation without labels, then add a small number of samples with labels.
We keep the first eight blocks of the generator frozen, distill them into a smaller model without beat labels, and train only a per-note classifier with piano labels.

The two symbolic trackers that we use for comparison are PM2S~\cite{liu2022pm2s}, a convolutional-recurrent network (CRNN), and M2BERT~\cite{wang2025m2bert}, a pretrained encoder that is fine-tuned for the beat tracking task.
Both were trained to track beats from labeled piano performances.

The proposed contributions of our work are:

\begin{enumerate}
  \item \textbf{A novel beat tracker that utilizes states of a music generator trained without beat labels and a lightweight classifier trained only on piano performances and used to predict beats and downbeats.} We call this approach the FrankenAMT. With the SVM classifier its mean beat F-measure on eight piano datasets is 76.6 and its mean downbeat F-measure 71.3 (PM2S: 74.2 and 58.3; M2BERT: 73.8 and 69.2).

  \item \textbf{Transfer to other instruments.} We demonstrate that it is possible to perform beat and downbeat detection of performances containing other instruments, although classifiers are trained only on piano labels. Moreover, the FrankenAMT with SVM classifier outperforms the PM2S and the M2BERT on all 16 non-piano datasets.

  \item \textbf{Compression.} Distillation without using beat labels shrinks the backbone from 158\,M to 24.4\,M parameters and keeps most of the beat and downbeat tracking performance. On the eight piano datasets the mean F-measures are 76.6 / 71.3 with the distilled model and 76.9 / 71.3 with the generator.
  \item \textbf{A comprehensive evaluation.} PM2S and M2BERT report beat tracking on one piano test set, and Murgul and Heizmann~\cite{murgul2025beat} on four datasets. We score FrankenAMT with five different classifiers on 24 datasets: 8 of piano and 16 of guitar, melody lines, strings, choir, ensembles, drums and transcribed audio.

\end{enumerate}

\section{Related Work}
In this section, we present the literature related to and relevant for our approach.
\paragraph{Symbolic beat tracking.}
Shibata et al.~\cite{shibata2021nonlocal} quantize the rhythm of transcribed piano notes with statistical models.
PM2S~\cite{liu2022pm2s} replaces such models with a convolutional-recurrent network that predicts beats and downbeats from the notes of a piano performance.
M2BERT~\cite{wang2025m2bert} pretrains an encoder on symbolic music and fine-tunes it on the training data of PM2S.
Murgul and Heizmann~\cite{murgul2025beat} train an encoder-decoder transformer that translates MIDI tokens into beat annotations.
They evaluate it on two piano and two guitar datasets and report lower beat scores on guitar than on piano.
All three neural trackers are trained or fine-tuned with beat labels.
\paragraph{Audio beat tracking.}
For audio, B\"ock et al.~\cite{bock2016joint} track beats and downbeats jointly with recurrent networks.
The output of such networks is commonly decoded with a dynamic Bayesian network (DBN), which constrains meter and tempo~\cite{foscarin2024beatthis}.
Beat This!~\cite{foscarin2024beatthis} removes this step and is trained on many datasets to cover a wide range of music.
We test a dynamic Bayesian network as post-processing in Section~\ref{sec:ablation}.

\paragraph{Symbolic music models.}
Symbolic music models are trained on music in symbolic form, most often in the standard MIDI format. A tokenizer converts a MIDI file into a sequence of tokens that the model takes as input. There are two groups of tokenizers. A sequential tokenizer writes every attribute of a note, such as its position, pitch and duration, as its own token. A compound tokenizer joins the attributes of one note into a single token. REMI~\citep{huang2020pop} is a sequential tokenizer, whereas CP (Compound Word)~\citep{hsiao2021compound} is a compound tokenizer.
MidiBERT-Piano~\cite{chou2021midibert} and MusicBERT~\cite{zeng2021musicbert} pretrain transformer encoders on symbolic music by masked prediction and fine-tune them for music understanding tasks.
Moonbeam~\cite{guo2025moonbeam} is an autoregressive transformer for symbolic music that is pretrained on 81.6 thousand hours of MIDI. Its authors fine-tune it for three music classification tasks and for conditional music generation.
M2BERT applies the same approach to beat and downbeat tracking. Its encoder is pretrained with two objectives: it corrects corrupted note tokens, and it predicts piano-roll features of the music. Its authors fine-tune it on 12 tasks. Two of the tasks ask whether a note lies on a beat or on a downbeat.
In all of these, the pretrained model is fine-tuned with task labels.
In our approach, we keep the first eight blocks of the generator frozen, distill them into a smaller model without beat labels, and train only a per-note classifier with piano labels.

\paragraph{Probing music models.}
Probing is an interpretability method that checks how well a concept can be detected in a particular inner state of a model~\cite{alain2016probes}. The following works apply it to music models.
MERT~\cite{li2024mert} is a self-supervised model trained on music recordings. Its authors evaluate it on 14 tasks, and beat tracking is one of them. They train a small classifier, in order to specialize on specific task.
Wei et al.~\cite{wei2024theory} probe two audio generators for music-theory concepts, among them tempo and time signature, and find that how well a concept is detected varies with model size and layer.
For symbolic music, MI-MIDI~\cite{pocwiardowski2026mimidi} probes two text-to-MIDI models and finds pitch, instrumentation, harmony and texture linearly decodable.
These works do not build a beat tracker for symbolic music from the intermediate state of a generator, but they help us to gain a better understanding of why we can utilize intermediate states as the backbone.

\paragraph{Distillation.}
Knowledge distillation is a method where we train a small model to reproduce the output of a larger model~\cite{hinton2015distilling}.
FitNets~\cite{romero2015fitnets} also use intermediate representations of the larger model as training targets.
DistilHuBERT~\cite{chang2022distilhubert} distills the hidden representations of a self-supervised speech model and reduces its size by 75\% while keeping most of its performance on ten distinct tasks. The tasks are from the SUPERB benchmark~\cite{yang2021superb}: phoneme recognition, keyword spotting, intent classification, speaker identification, emotion recognition, speech recognition, query-by-example spoken term detection, slot filling, speaker verification and speaker diarization.
We distill one intermediate state of a music generator, the state after its eighth block, without beat labels.

\section{Method}
\label{sec:method}

\begin{figure}[ht!]
  \centering
  \includegraphics[width=0.8\linewidth]{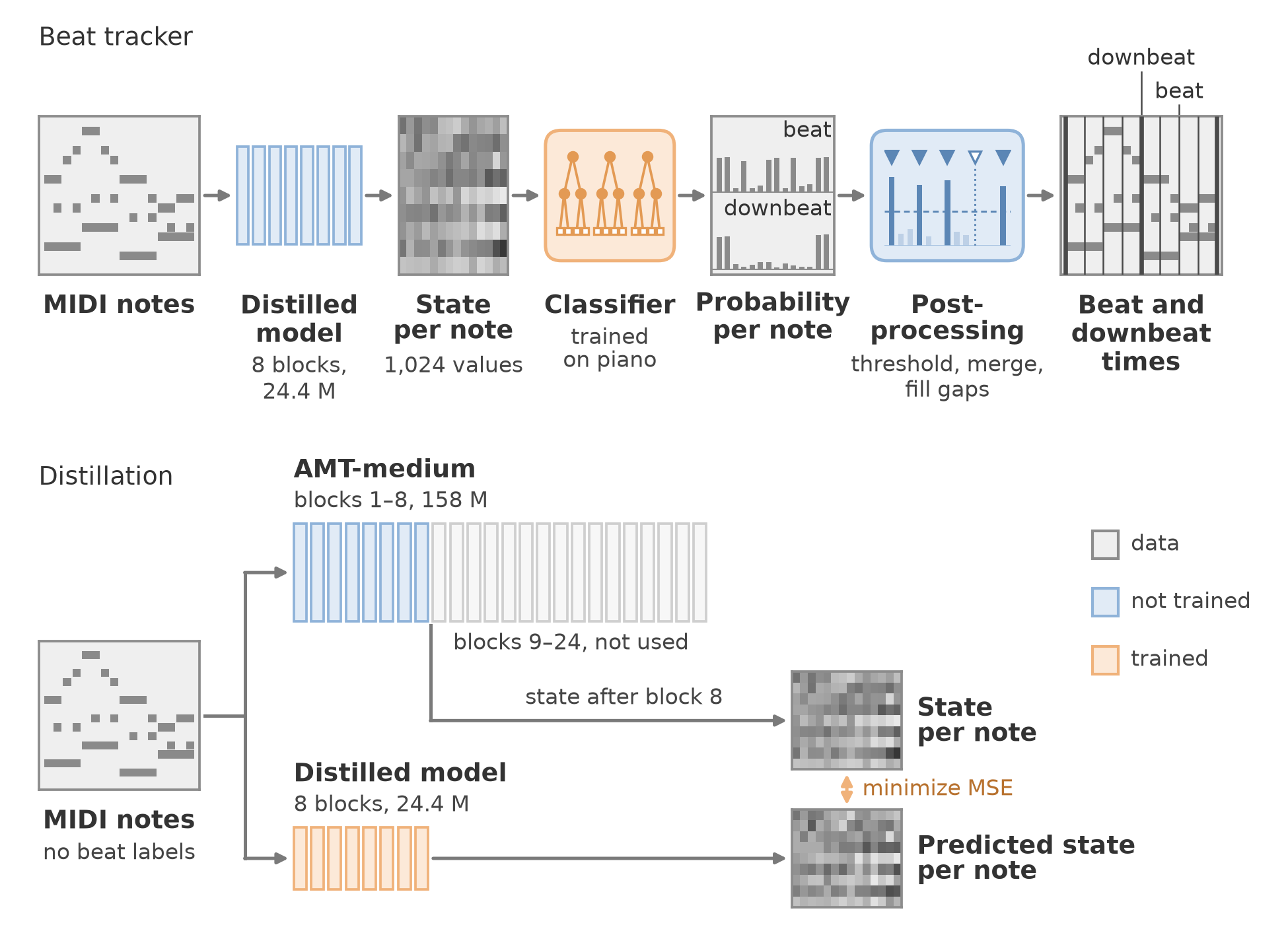}
  \caption{Flow graph.}
  \label{fig:flow}
\end{figure}

Figure~\ref{fig:flow} shows the tracker and the training of the distilled model. The upper picture shows the inference phase of beat tracking. We take a MIDI file, tokenize it with the AMT tokenizer, and run it through the distilled model. We then feed the state of every note to a binary classifier, which says whether the note is a beat or not. A second classifier does the same for downbeats. The post-processing turns these probabilities into beat and downbeat times. The lower picture shows the distillation. The first eight blocks of the generator compute the state of every note, and the distilled model is trained to reproduce this state by minimizing the mean squared error.

\subsection{Anticipatory Music Transformer}
The Anticipatory Music Transformer (AMT)~\cite{thickstun2024anticipatory} is an autoregressive transformer trained on Lakh MIDI.
It is a decoder-only transformer with a context of 1,024 tokens. 
AMT is designed for infilling. Infilling means that the model receives some notes of a piece and generates the notes around them. The given notes appear in the training sequences five seconds ahead of their onset time. AMT therefore learns to predict a note from the past notes and from given notes up to five seconds ahead.
It encodes every note as three tokens: an onset token, a duration token and a note token that joins instrument and pitch.
Times are quantized to 10 ms. 
AMT is available in three sizes, with 12, 24 and 36 blocks. We call them AMT-small, AMT-medium and AMT-large. We use AMT-medium. Its 24 blocks have width 1,024, which means that the state of every token has 1,024 values. It provides a good trade-off between parameter count and performance (Figure~\ref{fig:layers}, bottom).

The model receives the notes of a piece in the order of their onsets.
We set the instrument of every note to piano, because the classifiers are trained on piano performances only.
A piece is usually longer than the context of AMT, so we cut it into windows of consecutive notes.
Windows contain at most 335 notes. AMT takes at most 1,024 tokens in context, and every note takes three tokens. A window of 335 notes and one start token stays within this limit, with a small buffer. A window also spans at most 100 seconds, because the onset tokens of AMT cover only this range. Neighboring windows overlap by half: each window starts 167 notes after the previous one.
For every note we take the state at its onset token after eight blocks, which is the layer-normalized input of the ninth block and has 1,024 values. We number the layers by the blocks before them: layer 0 is the output of the token embeddings, and layer $k$ is the state after $k$ blocks. AMT-medium therefore has 25 layers, and the state that we use is layer 8. To select it, we trained the same per-note classifier on each of the 25 layers and measured the AUC on the validation split of the PM2S dataset (Section~\ref{sec:layer}). The AUC rises over the first blocks, is highest at layers 7 to 10 and falls slowly toward the output.

\subsection{The distilled model}
As mentioned above, we selected AMT-medium as our backbone. The first eight blocks of AMT-medium have 158\,M parameters. To match the size of compared approaches, we train a smaller transformer of 24.4 M parameters to output the same state for every note. It has 8 transformer blocks of width 480 with 8 attention heads. The blocks of the generator have width 1,024. It is trained from scratch and uses the token vocabulary of AMT. Two details differ from the generator: the queries and keys of its attention are layer-normalized, which kept training stable, and the embeddings of the onset tokens are factorized (rank 64) to save parameters. A linear layer maps its last state to the 1,024 values of the target. We train the distilled model without beat labels: the generator computes the target state of each window, and the smaller model is trained to reproduce it. The loss is the mean squared error between its output and the standardized state of the generator:
\begin{equation}
  \mathcal{L} = \frac{1}{ND}\sum_{n=1}^{N}\sum_{d=1}^{D}\left(\hat{z}_{n,d} - \frac{s_{n,d}-\mu_d}{\sigma_d}\right)^{2}.
  \label{eq:distill}
\end{equation}
Here $s_{n,d}$ is dimension $d$ of the generator's state at note $n$, and $\hat{z}_{n,d}$ is the output of the distilled model. $\mu_d$ and $\sigma_d$ are the mean and the standard deviation of dimension $d$ over training batches. $N$ is the number of notes in a batch and $D = 1{,}024$.

\subsection{Classifiers}
A classifier is trained to predict whether a note is a downbeat or not, and a second one, similarly, whether it is a beat or not.
We first use a support vector machine (SVM)~\cite{cortes1995svm}, which classifies each note from its state.
The state of a note contains the note and the notes before it, but not the notes after it, because the attention of the generator is causal.
We also train a bidirectional GRU~\cite{cho2014gru} with two layers on the sequence of note states. Compared to the SVM, the GRU uses the later notes as well.
A linear layer on the output of the GRU gives two probabilities for every note, one for beats and one for downbeats. We use two sizes of the GRU, with 256 and 768 hidden units, and call them GRU-256 and GRU-768.
We also average the probabilities of the SVM and of a GRU for every note. We write these two averages as SVM + GRU-256 and SVM + GRU-768.
This gives five classifiers.

\subsection{Post-processing}
The classifiers give one probability per note; beat and downbeat times are obtained with the same post-processing as PM2S~\cite{liu2022pm2s} approach, so that the comparison is consistent.
It has four steps.
First, a note is kept as a beat if its beat probability is above 0.5 times the highest beat probability among the notes within a 6 s window around it; downbeats use the same rule with a 12 s window.
Second, kept notes that lie less than 140 ms apart are merged into one beat. Its time is the midpoint between the first and the last onset of the group.
Third, if a note is labeled as a downbeat and there is no beat within 140 ms, we label it as a beat as well.
Fourth, missing beats are added in the gaps between the beats found so far. If a gap between two beats is about 2, 3 or 4 times the local median gap, evenly spaced beats are inserted, and a dynamic-programming pass then inserts 0 to 3 additional beats per gap.
The same post-processing is applied to the per-note probabilities of PM2S and of M2BERT.

\section{Datasets}

We perform experiments on 24 datasets, 8 containing piano performances and 16 containing other instruments. These instruments are guitar, strings, choir, drums, violin and flute. The remaining non-piano datasets contain ensembles of several instruments and mixed audio recordings.
The following paragraphs give the number of samples of each dataset and the notes that form its input.
The only labeled training data we use to train the tracker is the training split of PM2S. PM2S draws this split from ASAP~\cite{foscarin2020asap}, MAPS~\cite{emiya2010maps} and the Classical Piano-MIDI collection~\cite{krueger1996pianomidi}.

\paragraph{Piano.}
MAPS contributes the 29 performances, which constitute the test set of PM2S and of M2BERT.
Batik~\cite{hu2023batik} contains 36 performance MIDI recordings of Mozart sonata movements played by one pianist. Vienna 4x22~\cite{goebl2016vienna} contains 88 performance MIDI recordings: four excerpts, each played by 22 pianists. None of the Batik and Vienna 4x22 performances are part of the labeled training data. The labeled training data contains other performances of three of the four Vienna 4x22 compositions and of some Batik movements. These performances have the same notes as the test performances, but their timing differs. We keep both datasets because PM2S, M2BERT and our classifiers are all trained on this data, so the overlap is the same for all three.

Aside from the datasets above, we collected five more piano datasets to explore how well the trackers generalize: PianoCoRe, KRAISLER, RWC solo piano, Gangqinpu and MOSA.
We take performances from the A$^{*}$ subset of PianoCoRe~\cite{borovik2026pianocore} and remove those whose compositions appear in the labeled training data, in Lakh MIDI or in the data of M2BERT. This leaves 127 performances. Their notes are transcribed from piano recordings, and their labels are derived from score alignment.
KRAISLER~\cite{kim2026kraisler} has 20 piano and violin duets. We use only the piano track.
RWC solo piano has the 17 solo-piano items of the RWC Music Database~\cite{goto2002rwc} as aligned MIDI, 12 from its classical and 5 from its jazz collection.
Aligned MIDI is a MIDI file of a piece whose note times were aligned to the audio recording.
Gangqinpu~\cite{zeng2026gangqinpu} contributes 33 pieces. Its authors transcribed the MIDI from audio and derived the beat and downbeat labels automatically from score alignment. A music expert checked the labels of these 33 pieces for us. MOSA~\cite{huang2024mosa} contributes 56 piano performances of two compositions, Debussy's first Arabesque and the third movement of Mozart's sonata K.~331; its beat times are computed from the hand-corrected alignment of the played notes to the score. Other compositions from MOSA appear in the labeled training data or in MAESTRO and are therefore left out.

\paragraph{Guitar.}
GuitarSet~\cite{xi2018guitarset} has 176 recordings with annotated notes. Its beat and downbeat labels come from the metronome that the guitarists played along with.
Leduc~\cite{edwards2024leduc} has 408 ten-second segments of score MIDI aligned to recordings of jazz guitar. Score MIDI is a MIDI file made from a written score and not from a performance.
PDMX guitar has 198 guitar scores from PDMX~\cite{long2025pdmx} as score MIDI. Its beat and downbeat labels are the beats and bar lines written in the score.
GuitarSet-audio has 179 GuitarSet recordings transcribed from audio with basic-pitch~\cite{bittner2022basicpitch} transcriber.

\paragraph{Melody, strings and choir.}
We take three further sets of score MIDI from PDMX: 200 single melody lines, 200 scores for strings and 200 for choir. Their labels are also the beats and bar lines written in the scores.

\paragraph{Bands and ensembles.}
The band set has 140 multi-track songs from EMMeT~\cite{emmet2026}. The songs come from Lakh MIDI~\cite{raffel2016lakh} and GigaMIDI~\cite{lee2025gigamidi}. Music experts checked their bar lines and meters.

Lakh held-out has 136 MIDI files, those which were not used for the generator training.
Lakh MIDI holds several versions of the same songs: 53 of the 136 held-out items and 58 files of the band set have a near-duplicate in the generator's training split.
From the RWC Music Database we use four collections as aligned MIDI: Pop (99 items), Royalty-free (14), Jazz (50) and Classical (61).
In these six datasets the input is the pitched notes only, without drum tracks.
The 17 solo-piano items are also part of the RWC Classical and Jazz collections.

\paragraph{Drums.}
Groove MIDI~\cite{gillick2019groove} has 336 recorded drum performances; here the input is drum notes only. Its beat and downbeat labels come from the metronome that the drummers played along with. They might therefore be noisy.

\paragraph{Transcribed audio.}
Ballroom~\cite{gouyon2006ballroom} has 679 recordings and GTZAN~\cite{tzanetakis2002gtzan} has 989. Both datasets exist as audio only.
We transcribed each recording to notes with basic-pitch~\cite{bittner2022basicpitch}. The transcription contains pitched notes and no drum notes.
The beat and downbeat labels of Ballroom were annotated on the recordings by Krebs et al.~\cite{krebs2013rhythmic} and the labels of GTZAN were annotated by hand by Marchand et al.~\cite{marchand2015gtzan}.
The transcribed notes keep the times of the recording, so the labels are already aligned.

\section{Results}

\subsection{Experimental setup}
\label{sec:setup}

\paragraph{Evaluation.}
All scores are F-measures of beat and of downbeat times, written as beat / downbeat.
A predicted beat or downbeat counts as correct if it lies within 70 ms of an annotated one. This buffer is used in PM2S paper~\citep{liu2022pm2s} as well.
The first five seconds of a sample are not scored. The score of a dataset is the mean over its samples.
The post-processing described in Section~\ref{sec:method} is also applied to the per-note probabilities of PM2S and of M2BERT.

\paragraph{Input windows.}
Windows contain at most 335 notes. AMT takes at most 1,024 tokens in context, and every note takes three tokens. A window of 335 notes and one start token stays within this limit, with a small buffer. A window also spans at most 100 seconds, because the onset tokens of AMT cover only this range. Neighboring windows overlap by half: each window starts 167 notes after the previous one.

\paragraph{Training of the distilled model.}
The distilled model is trained on AMT's training split of Lakh MIDI~\cite{raffel2016lakh} and on piano performances from MAESTRO~\cite{hawthorne2019maestro} that are not part of the evaluation datasets. To obtain tempo robustness, every window is given a random tempo change, and the generator computes its target on the changed window. The model is trained for 400,000 steps with AdamW and a cosine learning-rate schedule. Each batch holds 64 windows, of which 51 are from AMT's training split of Lakh MIDI and 13 from MAESTRO. We keep this mixture fixed in order to maintain balanced training.

\paragraph{Training of the classifiers.}
A note counts as a beat note if its onset is within 70 ms of an annotated beat.
The classifiers are trained on the 1,818 performances of the training split of PM2S, and their settings are chosen on its 219 validation performances, as in the compared approaches.
The SVM uses a radial basis function (RBF) kernel in its approximate form. An exact RBF-kernel SVM compares every note with every other training note, which is not practical for a large training set. Each state is therefore first turned into 8,192 new values by a fixed random mapping (the random Fourier features), and a linear SVM is trained on those values. Rahimi and Recht~\cite{rahimi2007random} show that this behaves approximately like an SVM with the RBF kernel. The linear SVM is trained with the hinge loss for 8 epochs.
We train with three seeds and report the mean of their scores, in order to reduce the variance between runs.
As we mentioned in Section~\ref{sec:method}, two GRU variants are utilized, one with 256 hidden states and other with 768 hidden units.
We train the GRU with binary cross-entropy on chunks of 512 notes and stop when the validation AUC has not improved for 5 epochs.

\paragraph{Statistical tests.}
A higher mean F-measure can be the result of chance when the number of datasets is small.
We therefore test whether the differences between the approaches hold across the datasets.
We compare all approaches presented in Tables~\ref{tab:piano} and~\ref{tab:nonpiano}
for beats and for downbeats, on the 8 piano datasets and on the 16 other-instrument datasets.
The performed tests are nonparametric, meaning that they make no assumptions about the distribution of the scores. On every dataset the approaches are ordered by F-measure, and each receives its place in this order as its rank: 1 for the highest F-measure and 7 for the lowest.
The mean rank of an approach is the average of its ranks over the datasets.
The first test is the Friedman test~\cite{friedman1937ranks}. 
It allows us to compare more than two approaches on several datasets at once.
It examines whether the mean ranks differ more than expected by chance. It is used in its standard form, with the chi-square approximation for the $p$-value~\cite{demsar2006statistical}.
The null hypothesis is that all approaches perform the same, so for a significance level
$\alpha$, a $p$-value below $\alpha$ means that the approaches do not all perform the same.
We use a significance level $\alpha = 0.05$ in all our tests.
Friedman's test does not give us specific information on how the individual approaches compare.
The second test, the Nemenyi test~\cite{nemenyi1963distribution}, answers this.
Its threshold is called the critical difference (CD).
Two approaches are distinguishable if their mean ranks differ by at least the CD.
It is computed as $\mathrm{CD} = q_{\alpha}\sqrt{k(k+1)/(6N)}$, where $k$ is the number of approaches, $N$ is the number of datasets and $q_{\alpha}$ is the $(1-\alpha)$ quantile of the studentized range distribution for $k$ values and infinite degrees of freedom, divided by $\sqrt{2}$~\cite{demsar2006statistical}.
This distribution describes the difference between the largest and the smallest of $k$ independent standard normal values.
Seven approaches and $\alpha = 0.05$ give $q_{\alpha} = 2.948$.
This value gives a CD of 3.18 for the 8 piano datasets and 2.25 for the 16 other-instrument datasets.

Dem\v{s}ar~\cite{demsar2006statistical} recommends the Friedman test followed by the Nemenyi test for the comparison of multiple approaches on multiple datasets, and shows their result as a critical difference diagram.
The diagram places every approach at its mean rank on an axis.
A thick bar joins approaches whose mean ranks differ by less than the CD.
Two approaches are therefore distinguishable only if they are not both covered by the same bar.

\subsection{Choice of the layer}\label{sec:layer}
\begin{figure*}[!htbp]
  \centering
  \includegraphics[width=0.9\linewidth]{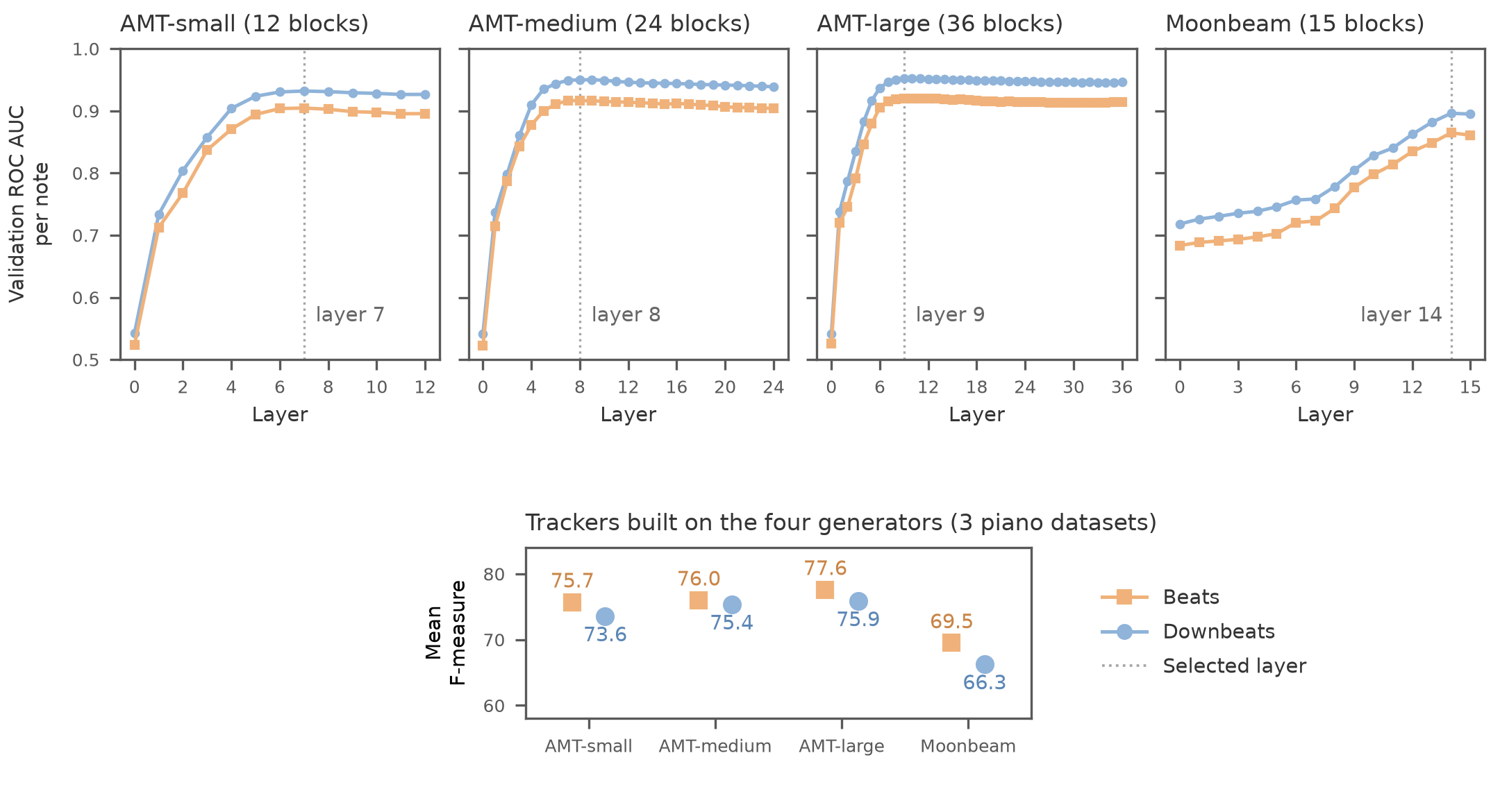}
  \caption{AUC per layer (top) and F-measure of the trackers (bottom) for the four generators.}
  \label{fig:layers}
\end{figure*}

Since the pilot trials have shown us that the internal states of AMT can be utilized as a backbone for a beat tracker, what remains is to select the optimal layer, i.e., the layer that contains the most information and at the same time requires the fewest parameters.
We train the same per-note classifier on every layer (XGBoost~\cite{chen2016xgboost}) of the three sizes of AMT and of Moonbeam~\cite{guo2025moonbeam}. We measure its AUC on one dataset, the 219 performances of the validation split of PM2S. We then build a tracker on the selected layer of each generator and score it on three piano datasets: MOSA, KRAISLER and Gangqinpu.
Figure~\ref{fig:layers} shows the AUC at every layer in its top row and the scores of the trackers in its bottom picture.
In AMT-medium the AUC is 0.52 for beats and 0.54 for downbeats at the embeddings, 0.88 and 0.91 after four blocks, and 0.92 and 0.95 at layer 8.
The highest AUC is at layer 7 for beats and at layer 9 for downbeats. We select layer 8 because it is a good trade-off between beats and downbeats.

At the last layer the AUC is 0.90 and 0.94, lower than at layer 8 for both.
AMT-small and AMT-large show the same shape as AMT-medium, and the layers chosen for them are 7 and 9.
The AUC of Moonbeam keeps rising almost to the last layer. It is highest at layer 14, for beats and for downbeats, and the Moonbeam tracker uses this layer.

Trackers built on top of the four generators at these layers, with the same classifier and the same training data, reach mean beat / downbeat F-measures of 75.7 / 73.6 for AMT-small, 76.0 / 75.4 for AMT-medium, 77.6 / 75.9 for AMT-large and 69.5 / 66.3 for Moonbeam over three piano datasets, MOSA, KRAISLER and Gangqinpu (Figure~\ref{fig:layers}, bottom).
The four generators also differ in training data and input. AMT-large and Moonbeam were trained on more data than AMT-small and AMT-medium. Moonbeam takes note velocity as input. Velocity is the value that MIDI stores for how strongly a note is played. MOSA does not provide it. On MOSA, KRAISLER and Gangqinpu the distilled model with XGBoost reaches 75.9 / 75.8.
The SVM on the generator state reaches 76.9 / 71.3 on the eight piano datasets, and the distilled model with the SVM reaches 76.6 / 71.3. The means over all 24 datasets are 73.0 / 66.1 and 72.5 / 65.2. The largest difference is on PDMX melody. The distilled model is 4.2 / 8.4 points lower there.

\subsection{Comparison with PM2S and M2BERT}
PM2S is used with its released weights. It has 27.5\,M parameters, of which 18.9\,M are utilized for beat and downbeat tracking. M2BERT is fine-tuned by us from its released checkpoint on the training split of PM2S, with one model for beats and one for downbeats. Each of the two M2BERT models has 61.0 M parameters. Our tracker consists of the distilled model, with 24.4 M parameters, and two SVM classifiers, one for beats and one for downbeats. Each classifier has 8,193 trained parameters and 8.4 M fixed random values. The GRU classifiers have 3.2 M and 18.9 M parameters respectively. The first eight blocks of AMT-medium, with 158 M parameters, are used only to train the distilled model. We train only the classifiers with beat labels, whereas all weights of PM2S are trained with beat labels, and all weights of M2BERT are fine-tuned with them.
 We also build trackers directly on the states of AMT-small, AMT-medium, AMT-large and Moonbeam, without a distilled model. These trackers use an XGBoost classifier, the same training split and the same post-processing. We use them only to compare the backbones in Figure~\ref{fig:layers}.
Tables~\ref{tab:piano} and~\ref{tab:nonpiano} give the scores on every dataset, for the distilled model with five classifiers and for PM2S and M2BERT. The $N$ represents number of samples per dataset in tables. The first column of Table~\ref{tab:nonpiano} groups the datasets by instrument. PDMX in the groups Guitar, Melody, Strings and Choir stands for PDMX guitar, PDMX melody, PDMX strings and PDMX choir. GuitarSet$^{\ast}$ stands for GuitarSet audio, Groove for Groove MIDI and RWC Royalty for the RWC Royalty-free collection.
The distilled model with the SVM reaches 72.5 / 65.2 on average over the 24 datasets. PM2S reaches 65.0 / 45.5 and M2BERT 64.2 / 58.1.
The means on the eight piano datasets are 76.6 / 71.3, 74.2 / 58.3 and 73.8 / 69.2. The means on the 16 other datasets are 70.5 / 62.1, 60.4 / 39.1 and 59.4 / 52.6.
The means with the SVM are 6.1 and 9.2 points lower on the other instruments than on piano. The means of PM2S are 13.8 and 19.2 points lower, and those of M2BERT 14.4 and 16.6.
Figure~\ref{fig:size} shows the means and the number of parameters of each approach.

\subsection{Piano}
SVM + GRU-768 has the highest piano global averages of the five classifiers, 76.9 / 72.8. The SVM reaches 76.6 / 71.3, GRU-256 75.1 / 68.9 and GRU-768 75.7 / 70.7. The SVM is higher than PM2S on the beats of 5 of the 8 piano datasets and higher than M2BERT on 5. The other four classifiers are higher than PM2S on 5 or 6 and higher than M2BERT on 6 or 7. The SVM, GRU-256 and SVM + GRU-256 are higher than PM2S on the downbeats of 7 datasets, and the other two classifiers on all 8. The classifiers are higher than M2BERT on the downbeats of 5 (SVM), 3 (GRU-256), 5 (GRU-768), 6 (SVM + GRU-256) and 6 (SVM + GRU-768) datasets. All five classifiers are lower than PM2S and M2BERT on the beats of MAPS. All five are lower than M2BERT on the downbeats of MAPS and Vienna 4x22. The two GRUs are higher than the SVM on the beats of MAPS, Batik and Vienna 4x22, by 1.7 to 6.8 points. The SVM is higher on the beats of the other five datasets.

The right parts of Figure~\ref{fig:size} (a, b) show the critical difference diagrams for piano.
Friedman's test finds no difference between the seven approaches on beats ($p = 0.17$).
In other words, the $p$-value is above the significance level, so we do not have enough evidence to conclude that the approaches differ on piano beats.
The Friedman test finds a difference on downbeats ($p < 0.001$).
The Nemenyi test separates SVM + GRU-768, SVM + GRU-256 and GRU-768 from PM2S on downbeats.
We do not have enough evidence to separate the SVM and GRU-256 from PM2S.
We also do not have enough evidence to separate M2BERT from any of the other approaches.

\begin{table*}[!htbp]
  \centering
  \caption{Piano datasets: beat / downbeat F-measure. The first five columns are our distilled model with different classifiers; `+' is the average of the probabilities of the two classifiers. $^{\dagger}$\,Test set of PM2S and M2BERT; see Section~\ref{sec:discussion}.}
  \label{tab:piano}
  \small
  \setlength{\tabcolsep}{3pt}
  \resizebox{\ifdim\width>\linewidth\linewidth\else\width\fi}{!}{%
  \begin{tabular}{@{}lrccccccc@{}}

    Dataset & $N$ & SVM & GRU-256 & GRU-768 & \begin{tabular}[b]{@{}c@{}}SVM\\+ GRU-256\end{tabular} & \begin{tabular}[b]{@{}c@{}}SVM\\+ GRU-768\end{tabular} & PM2S & M2BERT \\
    \hline
    MAPS$^{\dagger}$ & 29 & 81.2 / 73.2 & 83.7 / 76.8 & 82.9 / 78.4 & 83.5 / 77.3 & 83.2 / 78.4 & \textbf{93.5} / 77.3 & 88.0 / \textbf{82.7} \\
    Batik & 36 & 75.2 / 72.2 & 81.9 / 75.3 & 82.0 / 77.2 & 81.1 / 77.0 & 81.5 / \textbf{78.0} & \textbf{82.1} / 65.7 & 81.4 / 72.7 \\
    Vienna 4x22 & 88 & 78.8 / 69.5 & 84.4 / 76.1 & \textbf{84.8} / 78.4 & 83.1 / 76.9 & 84.5 / 78.0 & 83.8 / 65.4 & 80.1 / \textbf{79.6} \\
    PianoCoRe & 127 & \textbf{72.1} / 62.7 & 68.9 / 58.3 & 69.2 / 59.6 & 71.5 / 63.1 & 71.6 / \textbf{63.3} & 67.7 / 48.1 & 66.7 / 58.7 \\
    KRAISLER & 20 & \textbf{66.2} / \textbf{62.8} & 64.2 / 57.4 & 64.7 / 57.9 & 65.3 / 61.3 & 65.2 / 60.2 & 63.3 / 53.1 & 62.6 / 50.1 \\
    RWC solo piano & 17 & 67.6 / 62.0 & 65.0 / 61.2 & 64.7 / 62.2 & 67.6 / 64.6 & \textbf{67.8} / \textbf{65.9} & 59.9 / 41.4 & 62.8 / 61.5 \\
    Gangqinpu & 33 & \textbf{86.4} / \textbf{89.7} & 73.2 / 79.7 & 76.7 / 81.0 & 76.0 / 84.6 & 78.8 / 84.5 & 69.2 / 54.1 & 66.7 / 77.2 \\
    MOSA & 56 & \textbf{84.9} / \textbf{78.5} & 79.6 / 66.6 & 80.7 / 70.7 & 82.5 / 72.1 & 82.7 / 74.4 & 74.4 / 61.2 & 82.2 / 70.8 \\
    \hline
    Mean &  & 76.6 / 71.3 & 75.1 / 68.9 & 75.7 / 70.7 & 76.3 / 72.1 & \textbf{76.9} / \textbf{72.8} & 74.2 / 58.3 & 73.8 / 69.2 \\
    \hline
  \end{tabular}%
  }
\end{table*}

\subsection{Other instruments}
The SVM has the highest average beat score on the non-piano instruments, 70.5, and SVM + GRU-768 the highest average downbeat score, 63.0. The SVM reaches 70.5 / 62.1, GRU-256 66.6 / 58.7 and GRU-768 66.4 / 59.6. The averages with the SVM reach 69.8 / 62.5 and 69.3 / 63.0. The SVM is higher than GRU-256 on 14 of the 16 datasets for beats and on 14 for downbeats. It is higher than GRU-768 on 14 and 13. The SVM and the ensembles are higher than PM2S and M2BERT on all 16 datasets, both for beats and downbeats. The two GRUs are higher than PM2S on all 16. They are lower than M2BERT on the beats of Leduc and on the downbeats of the band set. A possible reason for the lower GRU scores is that the GRU learns the order of notes in piano music, which the SVM does not see in the first place.

\begin{figure}[!htbp]
  \centering
  \includegraphics[width=\linewidth]{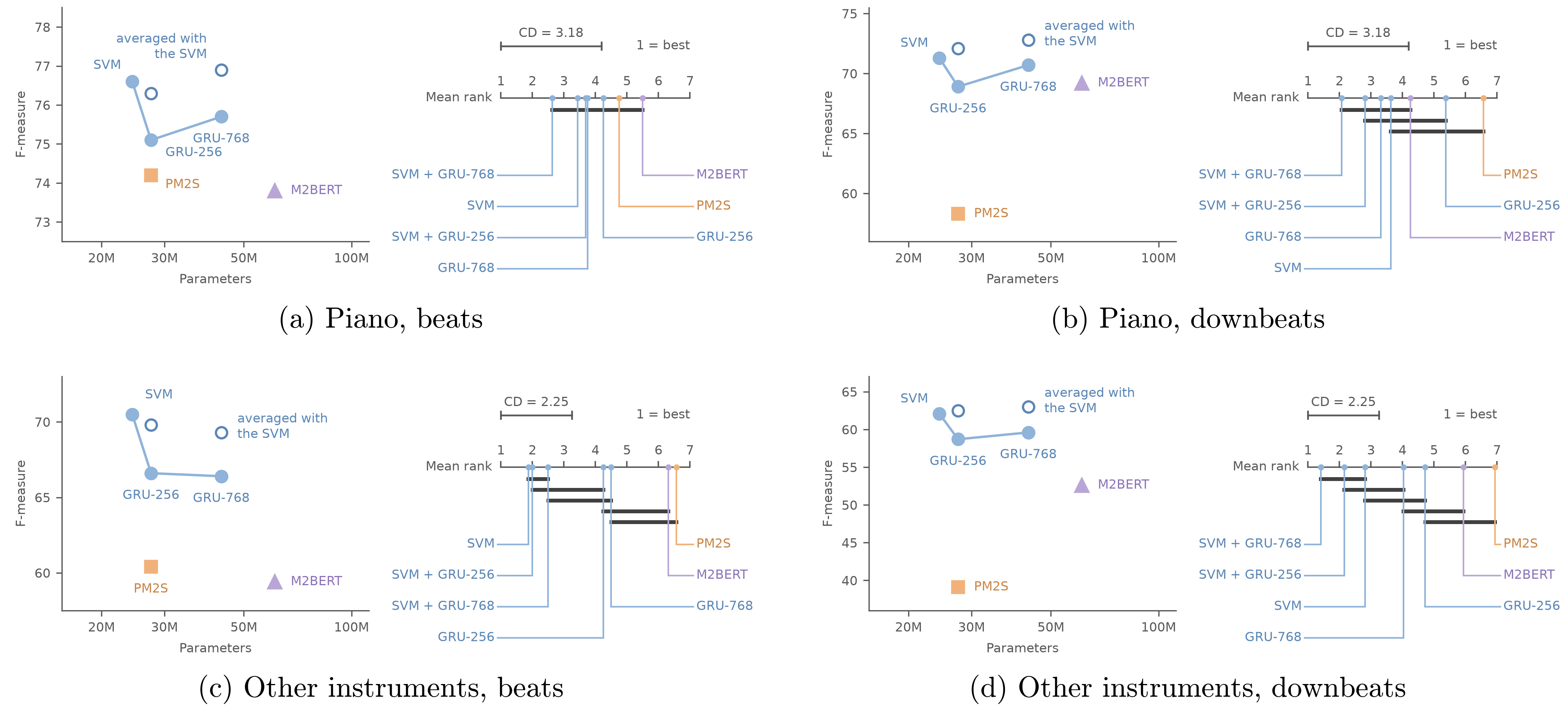}
  \caption{Mean F-measure and number of parameters of each approach (left of each picture) and critical difference diagram of the seven approaches (right of each picture), for piano and for the other instruments. Empty circles are the averages of the SVM with a GRU. In the diagrams the axis shows the mean rank over the datasets, and a thick bar joins approaches that are not distinguishable (Nemenyi test, $\alpha = 0.05$).}
  \label{fig:size}
\end{figure}

The Friedman test finds a difference on the other instruments for beats and for downbeats (both $p < 0.001$; right parts of Figure~\ref{fig:size} c, d).
The Nemenyi test separates the SVM and the two averages from PM2S and from M2BERT on both measures.
We do not have enough evidence to separate the two GRUs from M2BERT.
PM2S and M2BERT are joined by a bar in all four diagrams, so we do not have enough evidence to separate them.

\begin{table*}[!htbp]
  \centering
  \caption{Other instruments: beat / downbeat F-measure. The first five columns are our distilled model with different classifiers; `+' is the average of the probabilities of the two classifiers.}
  \label{tab:nonpiano}
  \small
  \setlength{\tabcolsep}{3pt}
  \resizebox{\ifdim\width>\linewidth\linewidth\else\width\fi}{!}{%
  \begin{tabular}{@{}llrccccccc@{}}
    Instruments & Dataset & $N$ & SVM & GRU-256 & GRU-768 & \begin{tabular}[b]{@{}c@{}}SVM\\+ GRU-256\end{tabular} & \begin{tabular}[b]{@{}c@{}}SVM\\+ GRU-768\end{tabular} & PM2S & M2BERT \\
    \hline
    Guitar & GuitarSet & 176 & \textbf{62.7} / 59.8 & 50.8 / 55.2 & 50.7 / 55.8 & 57.9 / \textbf{60.2} & 56.8 / \textbf{60.2} & 43.0 / 21.4 & 45.7 / 49.5 \\
     & Leduc & 408 & \textbf{52.8} / 42.2 & 47.5 / 42.8 & 47.6 / 43.3 & 51.2 / 45.5 & 51.3 / \textbf{46.1} & 41.3 / 29.4 & 47.8 / 38.0 \\
     & PDMX & 198 & \textbf{80.7} / 76.3 & 76.4 / 73.2 & 76.4 / 73.5 & 78.5 / \textbf{76.6} & 78.0 / 76.3 & 74.3 / 56.0 & 61.7 / 57.2 \\
     & GuitarSet$^{\ast}$ & 179 & \textbf{56.2} / 54.3 & 46.2 / 49.8 & 46.3 / 50.3 & 52.6 / 54.8 & 52.1 / \textbf{55.2} & 41.0 / 20.5 & 42.7 / 43.3 \\
    Melody & PDMX & 200 & \textbf{73.5} / 52.8 & 69.9 / 50.8 & 69.9 / 51.1 & 72.9 / 54.3 & 72.8 / \textbf{54.9} & 66.2 / 39.9 & 46.0 / 35.0 \\
    Strings & PDMX & 200 & \textbf{88.6} / 78.9 & 85.7 / 75.8 & 86.2 / 76.6 & 87.6 / 79.4 & 87.9 / \textbf{79.5} & 82.1 / 56.5 & 78.5 / 70.5 \\
    Choir & PDMX & 200 & \textbf{90.2} / 77.9 & 87.0 / 76.0 & 87.3 / 75.9 & 88.9 / 79.2 & 89.1 / \textbf{79.6} & 86.8 / 56.9 & 81.4 / 70.0 \\
    Drums & Groove & 336 & \textbf{75.8} / \textbf{50.6} & 67.8 / 39.2 & 67.0 / 39.0 & 74.6 / 47.7 & 72.6 / 45.5 & 62.2 / 18.0 & 58.2 / 29.7 \\
    Ensemble & Band set & 140 & 79.7 / \textbf{77.5} & 78.7 / 72.6 & 78.1 / 74.0 & \textbf{80.4} / 76.2 & 79.9 / 77.0 & 66.5 / 54.4 & 71.6 / 74.2 \\
     & Lakh held-out & 136 & 83.5 / 80.2 & 82.7 / 76.6 & 83.3 / 79.3 & 84.3 / 79.6 & \textbf{84.4} / \textbf{81.5} & 68.4 / 50.0 & 74.1 / 74.2 \\
     & RWC Pop & 99 & 72.6 / 69.5 & 75.4 / 65.7 & 74.2 / 68.8 & \textbf{76.7} / 69.1 & 75.4 / \textbf{71.5} & 64.3 / 43.0 & 63.3 / 60.8 \\
     & RWC Royalty & 14 & 93.3 / 76.3 & 92.5 / 76.5 & 91.4 / 79.2 & \textbf{93.5} / 77.6 & 92.2 / \textbf{79.9} & 82.2 / 60.7 & 87.4 / 72.8 \\
     & RWC Jazz & 50 & 55.3 / 58.7 & 58.0 / 55.9 & 56.9 / 56.5 & \textbf{58.9} / 58.5 & 58.0 / \textbf{58.9} & 46.9 / 33.0 & 48.3 / 48.4 \\
     & RWC Classical & 61 & 73.4 / 65.9 & 71.1 / 65.2 & 72.5 / 66.7 & 73.1 / 68.2 & \textbf{74.2} / \textbf{68.9} & 70.4 / 50.9 & 70.1 / 64.0 \\
    Audio & Ballroom & 679 & \textbf{47.8} / 42.4 & 40.1 / 37.5 & 39.7 / 37.5 & 44.8 / 42.5 & 44.5 / \textbf{42.6} & 37.5 / 20.0 & 39.1 / 31.6 \\
     & GTZAN & 989 & \textbf{41.8} / 30.2 & 35.7 / 26.5 & 35.3 / 26.2 & 40.4 / \textbf{30.7} & 39.9 / 30.2 & 33.1 / 15.8 & 34.8 / 22.9 \\
    \hline
    Mean &  &  & \textbf{70.5} / 62.1 & 66.6 / 58.7 & 66.4 / 59.6 & 69.8 / 62.5 & 69.3 / \textbf{63.0} & 60.4 / 39.1 & 59.4 / 52.6 \\
    Mean, all 24 &  &  & \textbf{72.5} / 65.2 & 69.4 / 62.1 & 69.5 / 63.3 & 72.0 / 65.7 & 71.9 / \textbf{66.3} & 65.0 / 45.5 & 64.2 / 58.1 \\
    \hline
  \end{tabular}%
  }
\end{table*}

\subsection{Classifiers}
We evaluated the distilled model with six classifiers on the 24 datasets (Table~\ref{tab:classifiers}).
All six are trained on the training split of PM2S, and their settings are chosen on its validation split.
Logistic regression is a linear classifier on the 1,024 values of the state and is trained with weighted binary cross-entropy and L2 regularization.
XGBoost has trees of depth 6, and its training stops when the validation AUC has not improved for 50 rounds, with at most 2,000 rounds.
The random forest has 300 trees with a depth of at most 16, and each split considers 256 of the 1,024 values.
The SVM and the two GRUs are trained as described in Section~\ref{sec:setup}.
The SVM has the highest mean beat F-measure over the 24 datasets, 72.5. Logistic regression reaches 71.7 and XGBoost 71.0.
XGBoost has the highest mean downbeat F-measure, 65.8. The SVM reaches 65.2 and logistic regression 64.6.
The two GRUs have the lowest means, 69.4 / 62.1 and 69.5 / 63.3.
The SVM has the highest piano means, 76.6 / 71.3, and logistic regression reaches 76.5 / 71.0. The SVM has the highest beat mean on the other instruments, 70.5, and XGBoost the highest downbeat mean, 63.4.
We use the SVM as the main classifier because it has the highest mean beat F-measure over the 24 datasets and the highest piano means of the six classifiers.

\begin{table*}[t]
  \centering
  \caption{Six classifiers on the distilled model: mean beat / downbeat F-measure}
  \label{tab:classifiers}
  \begin{tabular}{lccc}
    \hline
    Classifier & Piano (8) & Non-piano (16) & All (24) \\
    \hline
    Logistic regression & 76.5 / 71.0 & 69.3 / 61.4 & 71.7 / 64.6 \\
    SVM & \textbf{76.6} / \textbf{71.3} & \textbf{70.5} / 62.1 & \textbf{72.5} / 65.2 \\
    Random forest & 75.6 / 69.6 & 67.5 / 61.4 & 70.2 / 64.1 \\
    XGBoost & 75.3 / 70.8 & 68.9 / \textbf{63.4} & 71.0 / \textbf{65.8} \\
    GRU-256 & 75.1 / 68.9 & 66.6 / 58.7 & 69.4 / 62.1 \\
    GRU-768 & 75.7 / 70.7 & 66.4 / 59.6 & 69.5 / 63.3 \\
    \hline
  \end{tabular}
\end{table*}

\subsection{Augmentation, mask removal and DBN}
\label{sec:ablation}

Augmentation adds four copies of every training performance with varied tempo and shifted pitch. Their note times are multiplied by 0.80, 0.90, 1.10 or 1.20, and their pitches are moved by $+3$, $-2$, $+2$ or $-3$ semitones. Murgul and Heizmann~\cite{murgul2025beat} use the same kind of augmentation.

Mask removal drops the causal mask in the last two blocks of the distilled model, so that the state of a note also depends on later notes; the model is not retrained.
BehnamGhader et al.~\cite{behnamghader2024llm2vec} removed the causal mask from all layers of language models, without training, and report higher scores for one model (Mistral-7B) and lower scores for two others.

The third method replaces the post-processing with a dynamic Bayesian network (DBN), the post-processing commonly used in audio beat tracking~\cite{foscarin2024beatthis}.
It is a hidden Markov model whose hidden state is the position in the bar and the tempo, and it returns the most probable path through the bars.
It assumes a fixed set of bar lengths, a meter that never changes and a tempo that changes slowly within a set range. Its output therefore has a slowly changing tempo and one bar length for the whole piece.

Table~\ref{tab:ablation} shows the three aforementioned methods added to the base tracker, separately and in all combinations, for the SVM and for GRU-256.
Augmentation lowers the means of the SVM over the 24 datasets from 72.5 / 65.2 to 72.0 / 64.6.
Mask removal lowers them to 71.8 / 63.2.

The DBN lowers the mean beat F-measure of the SVM from 72.5 to 68.3 and its mean downbeat F-measure from 65.2 to 58.3.
The downbeat F-measure of the SVM with the DBN is lower on 22 of the 24 datasets.
Mask removal together with the DBN is the only combination above the base row of GRU-256 on both means (70.5 / 62.3, base 69.4 / 62.1). None of the tested combinations improves the overall performance over the SVM alone.

\begin{table*}[t]
  \centering
  \caption{Augmentation, mask removal and DBN added to the base tracker, separately and combined: beat / downbeat F-measure.}
  \label{tab:ablation}
  \small
  \setlength{\tabcolsep}{4pt}
  \resizebox{\ifdim\width>\linewidth\linewidth\else\width\fi}{!}{%
  \begin{tabular}{@{}llcccc@{}}
    \hline
    Classifier & Configuration & \begin{tabular}[b]{@{}c@{}}PianoCoRe\end{tabular} & GuitarSet & \begin{tabular}[b]{@{}c@{}}Lakh\end{tabular} & Mean (24) \\
    \hline
    SVM & Base & \textbf{72.1} / \textbf{62.7} & \textbf{62.7} / \textbf{59.8} & 83.5 / \textbf{80.2} & \textbf{72.5} / \textbf{65.2} \\
     & + augmentation & 71.6 / 62.6 & 62.1 / \textbf{59.8} & 82.9 / 79.0 & 72.0 / 64.6 \\
     & + mask removal & 72.0 / 60.4 & 61.2 / 56.4 & 82.9 / 77.1 & 71.8 / 63.2 \\
     & + DBN & 69.4 / 53.8 & 51.3 / 48.0 & 81.1 / 74.9 & 68.3 / 58.3 \\
     & + augmentation + mask removal & 71.4 / 60.7 & 59.8 / 56.7 & 82.5 / 76.0 & 71.2 / 62.8 \\
     & + augmentation + DBN & 71.1 / 55.3 & 52.3 / 47.4 & \textbf{83.6} / 72.7 & 71.5 / 57.0 \\
     & + mask removal + DBN & 69.2 / 52.1 & 51.2 / 46.5 & 80.3 / 74.0 & 67.9 / 57.3 \\
     & + all three & 70.5 / 55.2 & 52.0 / 45.9 & 82.8 / 70.7 & 71.1 / 56.2 \\
    GRU-256 & Base & 68.9 / 58.3 & 50.8 / 55.2 & 82.7 / 76.6 & 69.4 / 62.1 \\
     & + augmentation & 68.9 / 57.5 & 49.8 / 54.6 & 79.8 / 78.0 & 68.5 / 62.0 \\
     & + mask removal & 69.8 / \textbf{59.8} & 49.2 / \textbf{58.0} & 83.3 / 74.6 & 68.1 / \textbf{62.3} \\
     & + DBN & 67.9 / 54.3 & \textbf{56.7} / 47.9 & 81.5 / 72.4 & 67.5 / 56.0 \\
     & + augmentation + mask removal & 67.3 / 57.9 & 46.3 / 54.7 & 80.2 / 77.2 & 67.4 / 62.0 \\
     & + augmentation + DBN & 68.4 / 53.1 & 55.8 / 50.3 & 81.6 / 77.9 & 67.3 / 58.0 \\
     & + mask removal + DBN & \textbf{70.6} / 54.7 & 50.7 / 53.4 & 84.4 / 76.6 & 70.5 / \textbf{62.3} \\
     & + all three & 68.6 / 51.5 & 52.4 / 46.5 & \textbf{84.7} / \textbf{78.4} & \textbf{70.7} / 59.1 \\
    \hline
  \end{tabular}%
  }
\end{table*}

\section{Discussion}
\label{sec:discussion}

The published results of the symbolic trackers cannot be set side by side, because the papers differ in test data and in evaluation measures. A per-note F-measure scores whether each note is classified correctly as a beat note. An F-measure of beat times scores the beat times after the post-processing.
PM2S and M2BERT are tested on the same 29 performances from MAPS; PM2S reports F-measures per note and for beat times~\cite{liu2022pm2s}, whereas M2BERT does not report F-measures for beat times~\cite{wang2025m2bert}.
Murgul and Heizmann test on four datasets cut into segments of ten seconds~\cite{murgul2025beat}.
We therefore evaluated PM2S, M2BERT and the distilled model on the corpus of 24 datasets. We decoded the output of all three with the same post-processing and scored it with the same F-measure.
The released weights of PM2S reach 93.5 / 77.3 on its 29 test performances, scored as beat times. Its paper reports 86.2 / 69.8~\cite{liu2022pm2s}.
The M2BERT paper also notes that these weights score higher than the published values~\cite{wang2025m2bert}.
We trained PM2S again using the implementation from the official codebase: on the training split of its paper it reaches 85.3 / 68.0 on average (3 seeds), and on all performances, the test performances included, 95.5 / 90.3.
It is therefore possible that the released weights were trained with the test performances, but the weight file does not record its training data so we cannot show it.
We use the released weights in all tables, as the M2BERT paper does.
PM2S takes the velocity of every note as an input~\cite{liu2022pm2s}, while our approach and M2BERT do not.
We give PM2S the velocities of every dataset that has them.
Seven of the 24 datasets have no recorded velocities (GuitarSet's annotated notes, Leduc, the four PDMX sets and MOSA), and there PM2S receives one constant value.

For M2BERT we found no released model for beats or downbeats, so we fine-tuned both with the officially published scripts.\footnote{\url{https://github.com/york135/M2BERT}}
In ten runs with different seeds, five reach the published beat F-measure per note of 88.6, but the downbeat F-measure per note constantly lies between 80.7 and 83.6, below the published 83.9; we do not know the reason.
The tables use the run with beat / downbeat closest to the published value, both selected on MAPS.
Over the ten runs the mean of M2BERT over the 24 datasets is 64.8 / 58.1, compared with 64.2 / 58.1 for the selected runs.
M2BERT outputs one class per note~\cite{wang2025m2bert}; its beat times come from the post-processing.

We removed from the test data all performances that belong to the training or validation split of PM2S, which is also the labeled data of M2BERT and of our classifiers.
The 29 MAPS performances are the test part of that split and the only data on which both PM2S and M2BERT publish results.
We keep them in the tables with two caveats: the released PM2S weights may have been trained with them, and our M2BERT runs were selected on them.
On them the distilled model with the SVM reaches 81.2 / 73.2, below the released PM2S weights (93.5 / 77.3) and M2BERT (88.0 / 82.7) on both measures.
Compared with PM2S trained on the split of its paper, the distilled model with the SVM is 4.1 points lower on beats and 5.2 points higher on downbeats.
GRU-256 reaches 83.7 / 76.8 and GRU-768 82.9 / 78.4 on MAPS. Both are below M2BERT on both measures and below the released PM2S weights on beats. GRU-768 is above the released PM2S weights on downbeats. Vienna 4x22 has four compositions only, and three of them occur in the labeled training data as other performances (same notes, different plays).
Batik has the same kind of overlap for some of its movements.
Together with MAPS, these are the piano datasets on which both PM2S and M2BERT have a higher beat F-measure than the distilled model with the SVM.
On PianoCoRe, where the compositions of the labeled training data were left out, the distilled model with the SVM is higher than both.
The two GRUs are higher than PM2S and M2BERT on the beats of Vienna 4x22 (84.4 and 84.8). They are higher than M2BERT and 0.2 and 0.1 points below PM2S on the beats of Batik. GRU-768 is higher than PM2S and M2BERT on PianoCoRe on both measures. GRU-256 is higher than both on beats and 0.4 points below M2BERT on downbeats. A possible reason for the better performance of the AMT backbone compared with Moonbeam is that AMT is trained for infilling task and Moonbeam is not.

\section{Conclusion}
\label{sec:conclusion}
The distilled model has higher mean beat and downbeat F-measures than PM2S and M2BERT with each of the used classifiers.
The early layers of AMT already contain the information about beats and downbeats that our classifiers detect. The validation AUC is highest at layers 7 to 9 of 24 and does not rise in the later layers.
This does not hold for Moonbeam. Its AUC rises almost to the last layer (Figure~\ref{fig:layers}).
This information is linearly readable. Logistic regression on the state of the distilled model reaches 71.7 / 64.6 over the 24 datasets, and the SVM reaches 72.5 / 65.2.
The distilled model does not use note velocity. Further work will test whether note velocity as an input improves it.
Further work will also apply the approach to other domains (audio tasks). It will use methods of mechanistic interpretability to examine how the generator forms beat information.
\section*{Acknowledgements}

We acknowledge the EuroHPC Joint Undertaking for awarding the project EHPC-AIF-2026PG01-1249 access to the EuroHPC supercomputer Vega at IZUM, Slovenia. Furthermore, we wish to thank Andrija Peršun for hand-checking Gangqinpu dataset samples.

\bibliographystyle{unsrtnat}
\bibliography{main}

\end{document}